\documentclass[sigconf,nonacm]{acmart}

\AtBeginDocument{
  }

\newcommand{\hpcanalysis}{\texttt{hpcanalysis}}
\newcommand{\hpcviewer}{\texttt{hpcviewer}}
\newcommand{\readapi}{\texttt{Read API}}
\newcommand{\queryapi}{\texttt{Query API}}

\setcopyright{none}
\renewcommand\footnotetextcopyrightpermission[1]{}
\makeatletter\def\@shortauthors{}\makeatother

\begin{document}

\title{Agentic Performance Analysis of Heterogeneous \\and Large-Scale Parallel Applications}

\author{Dragana Grbic}
\affiliation{
    \institution{\textit{Department of Computer Science\\Rice University}}
    \city{Houston}
    \state{TX}
    \country{USA}
}
\email{drgrbic7@gmail.com}

\begin{abstract}
Performance tools for parallel applications produce profiles and traces from tens of thousands of processes, attributed to calling contexts on CPUs and GPUs, and interpreting them requires expertise in how they were measured. AI agents can write code and reason over data, but when they read performance databases directly, they can misinterpret the measurements. We present an agentic workflow for analyzing the performance of parallel applications, in which an AI agent queries HPCToolkit databases through \hpcanalysis{}, an interface that encodes the semantics of the measurements, and is guided by an analysis methodology that proceeds from the structure of the measurement to profiles and traces.

We applied this workflow to two executions. For a hybrid CPU--GPU execution of QMCPACK on Aurora, the agent discovered that the GPUs were busy only 10.7\% of the time and that the OpenMP worker threads spent most of their time waiting for the main thread of each MPI rank. For an execution of LAMMPS on Frontier across 32,768 MPI ranks with 3.5\,TB of performance data, the agent discovered that waiting across MPI ranks reflects coupling rather than load imbalance and that machine-wide stalls can spread across the whole machine within 60\,ms. On seven performance databases of six additional parallel applications, the agent with the interface and the guidance recovered 20\% more checklist items describing critical performance features than the agent reading the raw performance data directly.
\end{abstract}



\maketitle

\section{Introduction}
Analyzing the performance of parallel applications is challenging. Modern parallel applications coordinate work across many MPI ranks, CPU threads, and GPU streams, and understanding their performance requires correlating behavior across all of these parallel execution contexts. Exascale supercomputers such as Aurora~\cite{aurora,aurora_guide} at Argonne National Laboratory, Frontier~\cite{frontier,frontier_guide} at Oak Ridge National Laboratory, and El Capitan~\cite{elcapitan} at Lawrence Livermore National Laboratory combine thousands of compute nodes, multi-threaded CPUs, and GPUs. Performance measurement tools such as HPCToolkit~\cite{hpctoolkit_cpu,hpctoolkit_gpu,hpctoolkit_refinement} record massive volumes of performance profiles and execution traces for executions spanning thousands of compute nodes on these platforms. The resulting performance databases can reach terabytes, which makes their analysis difficult and time-consuming.

Traditionally, users have analyzed performance data in graphical user interfaces, such as \hpcviewer{}~\cite{hpctoolkit_cpu}, Vampir~\cite{vampir}, or Paraver~\cite{paraver}, manually exploring calling context trees, performance profiles, and execution traces. This approach provides no support for automating recurring analysis tasks and becomes highly inefficient at scale. To address these limitations, the HPC community has developed tools such as Hatchet~\cite{hatchet}, Thicket~\cite{thicket}, Pipit~\cite{pipit}, and \hpcanalysis{}~\cite{hpcanalysis_ics,hpcanalysis_arxiv}, which expose performance data through programmatic interfaces. With these tools, users can automate their analysis tasks by writing scripts against specialized interfaces. However, programmatic interfaces still require the user to design every analysis step, to implement it in code, and to know in advance which questions to ask of the performance data.

Recent advances in AI frameworks take this a step further. Coding AI agents built on large language models can write, execute, and iteratively refine analysis code on the user's behalf. However, giving an agent access to performance data alone is not sufficient. An agent that reads a performance database directly can compute correct numbers but misinterpret what they mean, because their meaning depends on how the measurements were made, not on the bytes on disk. We argue that this knowledge must be encoded explicitly---in the interface through which the agent accesses the performance data, and in the methodology that guides the agent when analyzing the data. Pairing an AI agent with an interface for programmatic performance analysis enables a new workflow: the user poses analysis questions in natural language instead of a programming language, and the agent translates them into requests that the programmatic interface understands and drives the subsequent analysis.

In this paper, we show how \hpcanalysis{}, a programmatic interface for scalable performance analysis, can be paired with an AI agent to automate the analysis of heterogeneous and large-scale parallel applications. We define an application-agnostic analysis methodology that guides the agent to read only the slices of data each analysis step requires. We use this agentic workflow to analyze two parallel applications in depth: a QMCPACK~\cite{qmcpack} execution on a heterogeneous Aurora compute node, and a LAMMPS~\cite{lammps} execution across 32,768 MPI ranks on Frontier. Finally, we evaluate the benefit of the programmatic interface and the analysis methodology in a controlled experiment that compares an agent working on raw performance data with an agent that uses the interface and is guided by the methodology.

This paper makes the following contributions:

\begin{itemize}
    \item \textbf{Agentic performance analysis.} We show how an AI agent paired with a programmatic interface and guided by an analysis methodology can drive the performance analysis of parallel applications.
    \item \textbf{An application-agnostic analysis methodology.} We define a methodology that orders the analysis from the smallest performance data to the largest, and we use it to guide the agent when analyzing applications.
    \item \textbf{Case studies across scales and domains.} We apply the agentic workflow to a smaller-scale scientific simulation and an extreme-scale molecular dynamics execution, in which the agent discovered machine-wide stalls that spread across 4,096 compute nodes within 60 milliseconds.
    \item \textbf{A controlled evaluation.} We show that an agent that uses a programmatic interface and is guided by an analysis methodology achieves substantially higher analysis accuracy than an agent working on raw performance data.
\end{itemize}

The remainder of this paper is organized as follows. Section~\ref{sec:related} reviews related work. Section~\ref{sec:workflow} presents the analysis methodology, agent guidance, and verification. Sections~\ref{sec:qmcpack} and~\ref{sec:lammps} present the case studies. Section~\ref{sec:evaluation} presents the controlled evaluation, and Section~\ref{sec:conclusion} concludes the paper.

\section{Background and Related Work}\label{sec:related}
In this section, we survey tools for measuring and analyzing the performance of parallel applications, describe the \hpcanalysis{} framework on which our agentic workflow for performance analysis builds, and position our work relative to recent efforts that apply AI to HPC software and performance analysis.

\subsection{Measuring the Performance of Parallel Applications}
The HPC community has developed numerous tools for measuring the performance of parallel applications. NVIDIA Nsight Systems~\cite{nsight_systems} traces system-wide activity to expose communication and I/O bottlenecks, while Nsight Compute~\cite{nsight_compute} examines the performance of individual GPU kernels. TAU~\cite{tau} and Score-P~\cite{scorep} instrument applications across various programming models. Caliper~\cite{caliper} and Extrae~\cite{extrae} intercept runtime calls and integrate performance annotations into source code. Execution traces collected with these tools can be explored in graphical user interfaces such as Vampir~\cite{vampir} and Paraver~\cite{paraver}. Scalasca~\cite{scalasca} automatically identifies wait states and their root causes in parallel executions~\cite{scalasca_waitstates}; it has analyzed parallel executions with up to 294,912 processes~\cite{scalasca_sweep3d}. ScalaTrace~\cite{scalatrace} compresses MPI communication traces losslessly so that they remain small at scale. Scalene~\cite{scalene} profiles the CPU, GPU, and memory usage of Python programs and separates time spent in Python code from time spent in native code.

HPCToolkit~\cite{hpctoolkit_cpu,hpctoolkit_gpu,hpctoolkit_refinement} combines statistical sampling of hardware counters with call stack unwinding to measure CPU and GPU code at low overhead, and attributes performance metrics to full calling contexts. Its measurement workflow produces a performance database with five kinds of performance data: a list of collected performance metrics; a list of parallel execution contexts, such as compute nodes, MPI ranks, CPU threads, and GPU streams; a global calling context tree that unifies the calling contexts observed across all parallel execution contexts; performance profiles that attribute performance metrics to calling contexts for each parallel execution context, together with a summary profile aggregated across them; and execution traces that record which calling context each parallel execution context was executing over time. To operate at scale, HPCToolkit stores only nonzero metric values~\cite{hpctoolkit_sparse}. Even so, measurements of executions spanning thousands of compute nodes can reach gigabytes of performance profiles and terabytes of execution traces. Exploring these massive databases manually in HPCToolkit's \hpcviewer{} graphical user interface is tedious and time-consuming, and it provides no support for automating recurring analysis tasks.

\subsection{Programmatic Analysis of Performance Data}
Several tools enable users to analyze performance data programmatically. PerfExplorer~\cite{perfexplorer} mines performance profiles with clustering, correlation, and regression analysis. Hatchet~\cite{hatchet} models a performance profile as a \texttt{GraphFrame} object that links a calling context tree to a Pandas~\cite{pandas} DataFrame table that stores performance metrics. Thicket~\cite{thicket} extends this model to ensembles of performance profiles collected across experiments, architectures, and scales. Pipit~\cite{pipit} analyzes execution traces from several file formats through a common Pandas DataFrame representation. PerFlow~\cite{perflow_1,perflow_2} and ScalAna~\cite{scalana_1,scalana_2} convert program executions into program abstraction graphs to locate the root causes of scaling losses. Prior work built on HPCToolkit~\cite{scalability_diagnosis} analyzes execution traces to diagnose scaling losses such as load imbalance, serialization, and frequent communication. These tools let users automate analysis workflows with scripts, but their interfaces are limited, particularly for analysis at scale: they load entire performance datasets into memory, store performance profiles in a dense format, and can analyze either performance profiles or execution traces, but not both.

\subsection{The \hpcanalysis{} Framework}
\begin{figure}[t]
    \centering
    \includegraphics[width=\columnwidth]{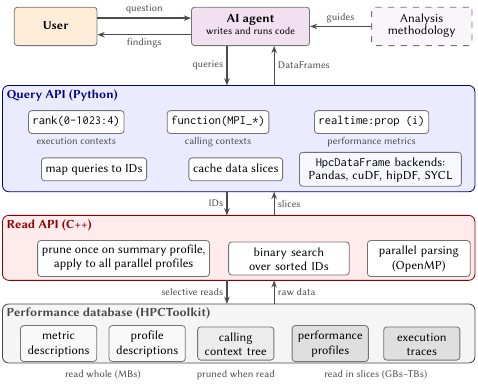}
    \caption{Agent-driven performance analysis with \hpcanalysis{}. An AI agent, guided by an analysis methodology, answers analysis questions by writing and executing scripts against the \queryapi{}, which ingests slices of data through the \readapi{}.}
    \label{fig:hpcanalysis}
\end{figure}

\hpcanalysis{}~\cite{hpcanalysis_ics,hpcanalysis_arxiv} is a framework for scalable, efficient, and interactive analysis of HPCToolkit performance databases. Figure~\ref{fig:hpcanalysis} shows its multi-layered architecture, together with the agent that drives it in our analysis workflow. Its central design principle is that no data is fetched until it is requested, and then only the slices of data that the current analysis step requires.

The \readapi{}, implemented in C++, ingests data from the performance database. It reads the small descriptive sections---the list of performance metrics and the list of parallel execution contexts---in their entirety on first access. When reading the calling context tree, it applies user-declared strategies for pruning code regions with low information content, such as library internals, line statements and loops, or calling contexts whose inclusive cost falls below a threshold. These pruning strategies are evaluated once on the summary profile, and the resulting decisions are propagated to every parallel profile. Performance profiles and execution traces are never read in full: the \readapi{} receives the IDs of the requested slices of data and extracts only those slices using memory-mapped files, binary search over sorted IDs, and OpenMP parallelism.

The \queryapi{}, implemented in Python, lets users request slices of data with query expressions rather than raw IDs. Profile expressions select parallel execution contexts: \texttt{rank(0-1023:4)} selects every fourth MPI rank among the first 1,024. Calling context expressions select call paths: \texttt{function(A).\allowbreak function(B)} selects function \texttt{B} called from function \texttt{A}. Metric expressions select performance metrics: \texttt{cputime:sum~(i)} selects the inclusive CPU time metric aggregated across all parallel profiles. The \queryapi{} maps these query expressions to raw IDs, caches the extracted data slices, and returns them as \texttt{HpcDataFrame}~\cite{hpcanalysis_arxiv} tables, a Pandas-compatible abstraction that can execute on CPUs or on NVIDIA, AMD, and Intel GPUs through \texttt{cuDF}~\cite{cudf}, \texttt{hipDF}~\cite{hipdf}, or a \texttt{SYCL}~\cite{sycl} backend.

Three properties make \hpcanalysis{} a suitable foundation for agent-driven performance analysis. First, it lets the agent control the volume of performance data it reads: each analysis step reads only the slices of data it needs, so the working set stays small regardless of the size of the entire performance database. Second, the programmatic interface is compact and textual: a query expression is a short string that composes naturally, which makes it a convenient target for translating questions posed in natural language, and every result produced by the agent can be traced to a script that invokes the \queryapi{}. Third, the interface encodes how the measurements were made: it resolves the sparse IDs used in the performance database into tables, exposes every root of the calling context forest, and distinguishes the aggregation and scope of each performance metric.

\subsection{AI for HPC Software and Performance Analysis}
The rapid progress of large language models (LLMs) has motivated a growing body of work on applying AI to HPC. The Ellora and Durban projects~\cite{ellora_durban}, funded by the U.S. Department of Energy, set research directions for making HPC software development more productive and trustworthy with AI. ChatHPC~\cite{chathpc} fine-tunes code-generation models under expert supervision to build assistants for HPC programming models and libraries. ParEval~\cite{pareval} evaluates how well LLMs can generate parallel code. KernelBench~\cite{kernelbench} evaluates whether LLMs can write correct and efficient GPU kernels. HPC-Bench~\cite{hpcbench} evaluates how well LLMs can optimize computational kernels in HPC workloads. Several tools feed performance information back to the model: PRAGMA~\cite{pragma} refines generated GPU kernels using hardware performance counters, Warpline~\cite{warpline} inserts tracing probes into GPU kernel binaries to guide iterative optimization, and ECO~\cite{eco} applies LLM-generated optimizations to critical code regions identified by fleet-wide profiling. A recent version of Scalene~\cite{scalene} can send a performance bottleneck to an LLM to suggest optimized code. These efforts focus on writing and optimizing code.

Closer to our work are tools that apply AI to performance analysis. Seer~\cite{seer} translates questions posed in natural language into targeted pipelines for analyzing and visualizing the performance of HPC applications. TraceLens~\cite{tracelens} analyzes GPU execution traces from PyTorch, JAX, and AMD's profiling tools, and its agentic workflow~\cite{tracelens_agentic} dispatches specialized agents to examine compute kernels, communication, and host-side idle time. KEET~\cite{keet} uses LLM agents to explain the performance of GPU kernels from Nsight Compute performance profiles and kernel source code. Our work differs from these efforts in three ways. First, we analyze entire parallel executions whose performance databases can reach gigabytes or terabytes, rather than individual kernels or smaller workloads. Second, we use a general-purpose coding agent rather than a purpose-built analysis pipeline: the domain knowledge resides in the \hpcanalysis{} interface and in an application-agnostic analysis methodology that guides the agent. Third, we evaluate the contribution of the \hpcanalysis{} interface and the analysis methodology directly, comparing a guided agent against the same agent working on the raw performance data.

\section{Agentic Performance Analysis}\label{sec:workflow}
Figure~\ref{fig:hpcanalysis} shows our analysis workflow: a user poses analysis questions in natural language, an AI agent translates them into query expressions that the \hpcanalysis{} framework understands, the framework extracts the requested slices of performance data, and the agent carries out the analysis and reports its findings. We used Claude Code~\cite{claude_code}, an agentic coding assistant, running the Claude Opus~5 model with a one-million-token context window. The workflow divides the work between the user and the agent. The user defines an analysis methodology, instructs the agent how to apply it, and verifies its results; the agent carries out the analysis. In this section, we describe the analysis methodology (Section~\ref{sec:methodology}), how we guided the agent to apply it (Section~\ref{sec:guidance}), and how we verified its results (Section~\ref{sec:verification}).

\subsection{Analysis Methodology}\label{sec:methodology}
Our analysis methodology is an application-agnostic sequence of analysis steps. It begins with the overall structure of the program execution and progressively narrows to the code regions, parallel execution contexts, and time intervals that explain its performance. Because the volume of performance data grows from the descriptive sections to the performance profiles and execution traces, we order the analysis steps from the smallest data to the largest. Each step reads only the slices of data that its analysis question requires, and its result determines what the next step reads:

\begin{enumerate}
    \item Establish the structure of the measurement from the descriptions of performance metrics and parallel execution contexts.
    \item Extract the pruned calling context tree and the summary profile, identify the execution phases and dominant code regions, and classify the execution time by activity.
    \item Examine how the critical code regions are distributed across parallel execution contexts using parallel profiles, sampling them where the scale of the execution requires it.
    \item Reconstruct the time-varying behavior of selected parallel execution contexts and time intervals from execution traces.
    \item Cross-check the findings across types of performance data and, where available, across measurements.
\end{enumerate}

Not every analysis requires every step, and the findings of a later step can send the analysis back to an earlier one. We packaged the analysis methodology as generic agent skills, publicly available in the \hpcanalysis{} repository~\cite{hpcanalysis_code}.

\paragraph{Structure of the measurement}
The first step reads only the two small descriptive sections. The list of performance metrics reveals the sampling source---for instance, CPU time, which accrues only while a thread executes on a core, or real time, which accrues whether a thread is running, blocked, or waiting---and which GPU metrics were collected, such as kernel execution, data movement, and synchronization. The list of parallel execution contexts reveals how many compute nodes, MPI ranks, CPU threads, and GPU streams the execution used. This step is inexpensive even for performance databases of several terabytes, and its results determine how every subsequent metric must be interpreted: under CPU-time sampling, for example, a blocked thread leaves no samples behind and may be absent from the database entirely.

\paragraph{Calling context tree and summary profile}
Traversing the calling context tree from its root reveals which call paths occurred in the program execution. Strategies for pruning code regions with low information content keep the tree tractable, even for large-scale executions that produce hundreds of thousands of calling contexts. The calling context tree is examined together with the summary profile, which answers questions such as in which code regions the application spends most of its time, which code regions execute on the CPU and which on the GPU, how the inclusive cost of a node divides between its exclusive cost and the costs of its descendants, and whether some performance metrics are missing or anomalous. A particularly useful step is to classify the execution time by the kind of activity each calling context performs---computation, communication, or waiting---by matching call paths and load modules.

\paragraph{Parallel profiles}
Parallel profiles reveal how the time spent in each code region is distributed across MPI ranks, CPU threads, and GPU streams. They show whether the work of a critical code region is balanced, whether some code regions execute on only a few parallel execution contexts while the rest wait, and whether some parallel execution contexts are idle, blocked, or execute unexpected code. Comparing the distributions of different performance metrics across parallel profiles---with coefficients of variation and coefficients of correlation---distinguishes a true load imbalance, in which some parallel execution contexts perform more work, from coupling, in which parallel execution contexts perform the same work but wait for one another. For executions spanning thousands of compute nodes, the agent can estimate results on a sample of parallel profiles and extend the sample until the estimate is conclusive, or request only selected calling contexts and performance metrics for every parallel profile, which keeps the extracted data small even at full scale.

\paragraph{Execution traces}
Parallel profiles collapse the time dimension, so they cannot answer questions such as what the other parallel execution contexts were doing while a particular thread was blocked. Execution traces can: they reconstruct the timeline of the execution, show whether particular MPI ranks consistently arrive first while others wait, expose repeated behavior and whether its iterations are balanced, and locate rare events, such as stalls, that contribute little to aggregate parallel profiles but much to the execution time. Each trace event identifies a calling context tree node, so the analysis must choose the depth at which to examine time-varying behavior: near the root, all parallel execution contexts execute the same code, while near the leaves their behavior diverges. Because full execution traces of a large-scale execution hold an enormous number of events, the agent extracts them selectively: the entire execution traces of a few parallel execution contexts chosen from the parallel profiles, or short intervals of many parallel execution contexts around an event of interest.

\paragraph{Cross-checking}
Much of the insight from an analysis comes from correlating different types of performance data. A time interval that appears as idleness in the execution traces can be explained by the sampling source of the performance profiles, and a bottleneck in the summary profile can be traced to specific parallel execution contexts and time intervals. When two measurements of the same execution are available, such as performance profiles collected with different sampling sources, comparing them separates what the application does from what each measurement can observe.

\subsection{Agent Guidance}\label{sec:guidance}
We guided the agent in three stages: we introduced it to the \hpcanalysis{} framework, taught it our analysis methodology, and calibrated it on executions whose performance we already understood.

\paragraph{Introducing the framework}
We instructed the agent to install the \hpcanalysis{} framework in a virtual environment and to read its source code together with its interface specification. The agent primarily used the \queryapi{}, which lets it translate questions posed in natural language into query expressions.

\paragraph{Teaching the analysis methodology}
We instructed the agent to read, step by step, the analysis methodology described in Section~\ref{sec:methodology}, which specifies which types of performance data to examine first, how to proceed from the structure of the measurement to the performance profiles and execution traces, and how to keep the volume of data it reads small.

\paragraph{Calibration}
We calibrated the agent on applications whose performance we already understood. We asked the agent to analyze two scaling studies of OpenMC~\cite{openmc} on Polaris~\cite{polaris,polaris_guide}, one increasing the number of MPI ranks and one increasing the number of OpenMP threads, both up to 32 parallel workers, and a 100,000-rank execution of AMG~\cite{amg,boomeramg} on Aurora. For both applications, we read the agent's performance reports and the code it generated, checking whether it called the appropriate \queryapi{} methods. After observing that the agent produced correct results and used the \queryapi{} as intended, we used it to analyze new applications.

\subsection{Verification}\label{sec:verification}
When analyzing applications, we verified the agent's results in several ways.

\paragraph{Inspecting the generated code}
Every analysis the agent performs is a script that invokes the \hpcanalysis{} interface, so every result can be traced to explicit code. For all case studies, we checked whether the scripts called the appropriate \queryapi{} methods with correct query expressions and applied the correct transformations to the resulting DataFrame tables.

\paragraph{Cross-checking with \hpcviewer{}}
We opened the same performance databases in \hpcviewer{} to confirm that the agent's results from the performance profiles matched, and compared the agent's reconstruction of time-varying behavior against \hpcviewer{}'s trace view.

\paragraph{Domain expertise}
We judged whether the agent's results were plausible based on our experience in measuring and analyzing the performance of parallel applications. For the case studies presented in Sections~\ref{sec:qmcpack} and~\ref{sec:lammps}, we discussed the results with a domain expert familiar with the analyzed applications.

\paragraph{Re-executing the generated code}
For several analyses, we re-executed the agent's generated code and checked intermediate results; for example, we verified that the slices of execution traces it extracted, resolved through the calling context tree, yielded the code regions reported in its analysis.

\paragraph{Repeated sessions}
For several analyses, we started a fresh session with a new instance of the agent, repeated the analysis, and compared and verified the results.

\section{Analyzing a Hybrid CPU--GPU Application}\label{sec:qmcpack}
Our first case study is an execution of QMCPACK~\cite{qmcpack} on Aurora. QMCPACK is an open-source quantum Monte Carlo package for computing the electronic structure of atoms, molecules, and solids. We built QMCPACK with the Intel oneAPI software stack in its real-valued, mixed-precision GPU configuration and measured a workload that occupied a single compute node and was configured with six MPI ranks, each running nine CPU threads---a main thread, seven OpenMP worker threads, and an MPI progress thread---and driving one GPU stream. We measured the workload twice, once with CPU time as the sampling source and once with real time. In the remainder of this section, we call these two measurements the CPU-time and the real-time databases.

After instructing the agent how to use the analysis methodology described in Section~\ref{sec:methodology}, we asked it to apply the methodology to the QMCPACK workload. In this section, we describe what the agent automatically discovered about the workload. All figures in this section were generated by the agent.

\subsection{Execution Phases and Dominant Code Regions}
\begin{figure}[t]
  \centering
  \includegraphics[width=\columnwidth]{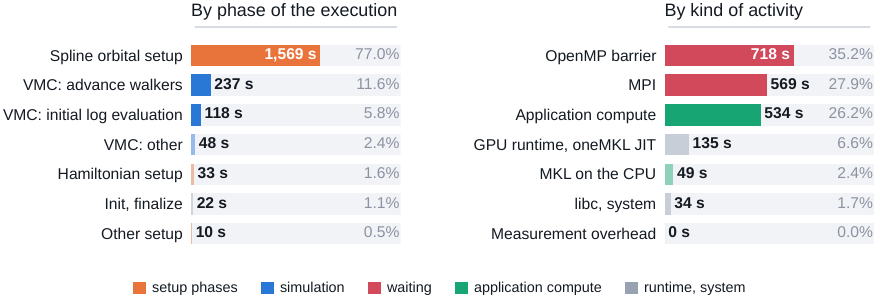}
  \caption{CPU time in the QMCPACK execution, split by execution phase (left) and by kind of activity (right). The setup of spline orbitals accounts for 77\% of the total CPU time; the two largest categories of activity are OpenMP barrier spinning and MPI communication.}
  \label{fig:qmcpack-breakdown}
\end{figure}

To determine where the execution spends its time, the agent examined the CPU-time database and grouped the CPU time by execution phase, as shown in Figure~\ref{fig:qmcpack-breakdown} on the left. The CPU time metric counts only the time a thread spends executing on a core. Of the total accumulated CPU time, the setup of spline orbitals accounts for 77\%, the Monte Carlo phase that performs the actual science accounts for 19.8\%, and the remainder is spent constructing the Ewald Hamiltonian, in initialization and finalization, and in the rest of the setup.

Grouping the same CPU time by kind of activity, as shown in Figure~\ref{fig:qmcpack-breakdown} on the right, revealed that only a quarter of the CPU time is application compute. The largest single category is OpenMP barrier spinning at 35.2\%, followed by MPI communication at 27.9\%. The simulation phase is well served: it is short, it is where the GPUs are used, and it accounts for a fifth of the total CPU time. The cost of the execution lies almost entirely in the setup phase, in which most threads wait. The real-time database confirms this: the compute time stays almost the same as in the CPU-time database, while the time spent in the enclosing regions grows, because threads wait there.

\subsection{GPU Utilization and Data Movement}
\begin{figure}[t]
  \centering
  \includegraphics[width=\columnwidth]{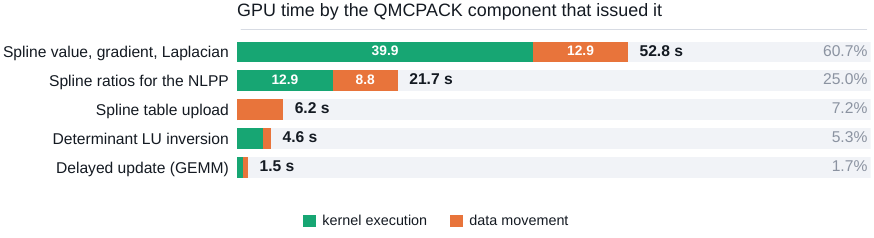}
  \caption{GPU time in the QMCPACK execution, attributed to the component that issued it and split into kernel execution and data movement. Two spline evaluation routines account for 86\% of GPU time, and a third of all GPU time is spent moving data rather than computing.}
  \label{fig:qmcpack-gpu}
\end{figure}

To determine what the six GPU streams were doing, the agent aggregated the GPU metric families---kernel execution, memory allocation, memory copies, and synchronization. Across the execution, the GPUs are busy only 10.7\% of the time, and the idleness is not spread evenly: the GPUs are starved during the serial setup phase and then saturated while the Monte Carlo simulation runs. Figure~\ref{fig:qmcpack-gpu} breaks GPU time down by the QMCPACK component that issued it. Two spline evaluation routines account for 86\% of GPU time, and a third of all GPU time is spent moving data rather than computing. Moreover, 80\% of GPU kernel execution time belongs to anonymous kernels whose names HPCToolkit could not resolve, because the OpenMP offload and oneMKL runtimes generate them at run time and no symbol ever reaches the performance database. The agent reconstructed their identity from the CPU calling contexts that launched them.

Unlike the CPU-side measurements, the GPU-side measurements do not depend on the sampling source, because HPCToolkit obtains them not by sampling but by intercepting the Level Zero runtime and recording each kernel launch, copy, and synchronization as it happens. The real-time database therefore reports the same number of kernel launches, the same number of copies, and the same component breakdown to within a few percent as the CPU-time database. The host side of data movement is different. Reading the orbital file from disk costs each MPI rank 0.5 seconds of CPU time but 3.9 seconds of real time, because the read blocks and a blocked thread consumes no CPU time. Similarly, the time the CPU spends inside the GPU offload runtime grows from 135 to 292 seconds, the difference being time the host spends blocked in the runtime rather than executing it.

\subsection{Load Balance Across Ranks, Threads, and GPU Streams}
\begin{figure}[t]
  \centering
  \includegraphics[width=\columnwidth]{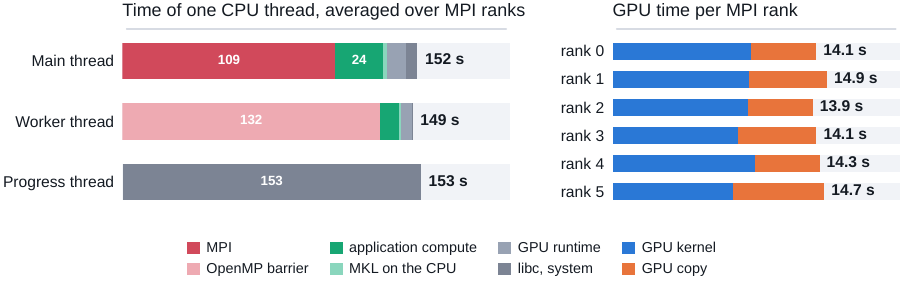}
  \caption{Load balance in the QMCPACK execution, measured with real-time sampling. Left: time spent by the main thread, OpenMP worker threads, and the MPI progress thread, averaged over the six MPI ranks. Right: GPU time per MPI rank, split into kernel execution and data movement.}
  \label{fig:qmcpack-balance}
\end{figure}

The summary profile describes the execution as a whole. To determine whether the work is evenly spread across MPI ranks, CPU threads, and GPU streams, the agent compared performance metrics across parallel profiles. For this analysis, it used the real-time database, because a thread that is blocked or waiting consumes no CPU time and would otherwise vanish from the comparison. Thread time is well balanced across the six MPI ranks, with a coefficient of variation of 0.007\%. GPU time is less balanced, with a coefficient of variation of 2.6\% for total GPU operation time and 14.8\% for data movement, as shown in Figure~\ref{fig:qmcpack-balance} on the right.

The imbalance is not in how long the threads are alive but in what they do while they are. The left panel of Figure~\ref{fig:qmcpack-balance} shows the difference. The main thread spends 72\% of its time in MPI. OpenMP worker threads spend 89\% of their time waiting at an OpenMP barrier. The MPI progress thread spends all of its time waiting. The OpenMP worker threads are not idle because they have been left out of the setup phase; they are inside it, holding cores, and waiting on the one thread per MPI rank that is doing the work.

\begin{figure}[t]
  \centering
  \includegraphics[width=\columnwidth]{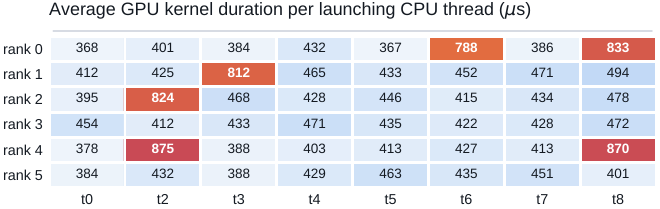}
  \caption{Average duration of the five anonymous GPU kernels, attributed to each launching CPU thread. Every launching thread launches the same number of these kernels, yet six threads see them take roughly twice as long as the median. Thread \texttt{t1} is the MPI progress thread and launches none.}
  \label{fig:qmcpack-heat}
\end{figure}

An imbalance also appears on the GPU side, at thread granularity, as shown in Figure~\ref{fig:qmcpack-heat}. For the five anonymous GPU kernels identified earlier, the agent computed the average duration attributed to each launching CPU thread. Every launching thread launches the same number of these kernels, but the kernel durations differ across threads. The median thread sees them take 432\,\textmu{}s, but six threads---two each in MPI ranks 0 and 4 and one each in MPI ranks 1 and 2---see them take between 788 and 875\,\textmu{}s on average. The affected threads do not share a common thread index across MPI ranks, and two MPI ranks show none at all, which argues against a systematic cause such as thread affinity; a plausible explanation is transient contention on the single stream each MPI rank shares, although the measurements alone cannot confirm it. The CPU-time database flagged the same number of outlier threads at the same magnitude, but a different set of threads, which confirms that the effect is real but that no particular thread is responsible for it.

When the agent ran the same analysis against the CPU-time database, the main thread appeared to accumulate 127.9 seconds against only 30.6 for each OpenMP worker thread, a factor of four that looks like a severe imbalance. However, this is only the time each thread spent executing on a core. The time the OpenMP worker threads spent waiting at the barrier appeared as 17.1 seconds instead of 132.3, because an OpenMP barrier spins briefly before parking the thread and only the spinning consumes CPU time. The MPI progress thread was completely absent from the CPU-time database. The main thread's MPI time was similar in both databases, because the MPI implementation busy-polls and its waiting is charged to the CPU.

\subsection{Reconstructing the Execution Timeline from Traces}
\begin{figure}[t]
  \centering
  \includegraphics[width=\columnwidth]{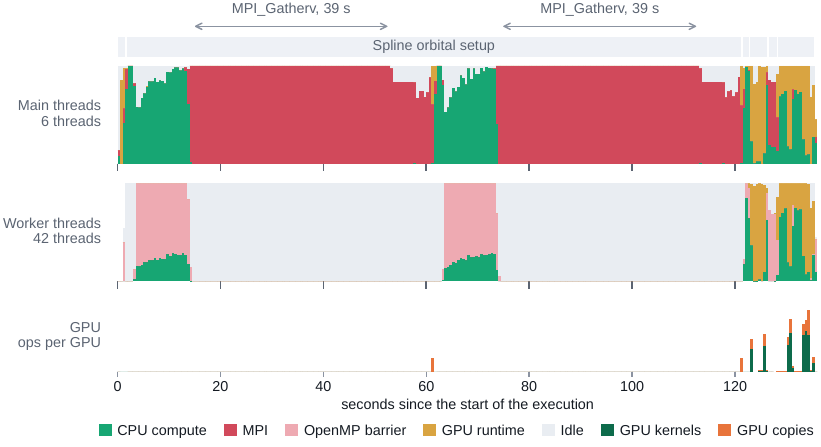}
  \caption{The QMCPACK execution timeline reconstructed from the CPU-time database. The upper lanes show how the six main threads and the 42 OpenMP worker threads divide their time; the lower lane shows the estimated number of concurrent operations per GPU.}
  \label{fig:qmcpack-timeline}
\end{figure}

The results so far came from performance profiles, which record how much time was spent in each code region but not when it was spent. To determine the latter, the agent reconstructed the execution timeline from the execution traces in the CPU-time database. Figure~\ref{fig:qmcpack-timeline} shows the reconstructed timeline, in which the agent separated the six main threads from the 42 OpenMP worker threads.

The reconstructed timeline confirms the phase boundaries the performance profiles implied and puts exact timestamps on them. The setup phase runs from 1.6 to 121.3 seconds, the simulation phase from 122.8 to 135.6 seconds, and the whole execution finishes in 135.7 seconds. Within the setup phase, the main threads spend 77\% of their time in MPI, while the OpenMP worker threads spend 14\% of their time spinning at an OpenMP barrier and record no samples after that. They record no samples because a thread that is parked after spinning briefly at a barrier consumes no CPU time; the real-time database shows that the worker threads spent most of their time waiting at the barrier.

The dominant feature recovered from the execution traces is a pair of \texttt{MPI\_Gatherv} episodes, each lasting about 39 seconds. The execution traces show that all six MPI ranks enter these episodes within 4\,ms of one another and leave within 21\,ms, which rules out rank skew as the cause. The five non-root MPI ranks spend 35.3 to 35.8 seconds blocked inside the send and 3.5 to 4.1 seconds packing their contribution into a derived datatype, while the root MPI rank spends 39.1 seconds unpacking the derived datatype and only 0.3 seconds waiting to receive. The gather is therefore limited neither by the network nor by load imbalance; it is serialized on a single MPI rank performing datatype unpacking.

\section{Analyzing a Massively Parallel Application}\label{sec:lammps}
Our second case study is a large-scale execution of LAMMPS~\cite{lammps} on Frontier. LAMMPS is an open-source molecular dynamics code that simulates the motion of atoms, molecules, and particles. The workload ran on 4,096 compute nodes with eight MPI ranks per node, one for each graphics compute die, for a total of 32,768 MPI ranks. We measured the workload by sampling on the real-time timer and intercepting the HIP runtime, so that both the CPU and the GPU costs of every MPI rank were recorded. The resulting performance database contains 3.5\,TB of data, of which 3.0\,TB are execution traces. As in our first case study, we asked the agent to apply the analysis methodology described in Section~\ref{sec:methodology} to the LAMMPS workload. All figures in this section were generated by the agent.

\subsection{Analyzing Terabytes of Performance Data in Stages}
Since the performance database is too large to read at once, the agent read it in stages, ordered from the smallest data to the largest, as the analysis methodology recommends. This way, each stage guides the analysis and decides what to read next. Table~\ref{tab:lammps-stages} lists each stage and the amount of data it returned.

\begin{table}[t]
  \caption{Analysis stages for the LAMMPS execution, ordered from the smallest performance data to the largest. Each stage decides what to read next.}
  \label{tab:lammps-stages}
  \footnotesize
  \begin{tabular}{@{}rp{0.55\columnwidth}p{0.33\columnwidth}@{}}
    \toprule
    & Analysis stage & Data returned \\
    \midrule
    1 & Metadata for metrics and profiles & 352 metrics, 131,072 profiles \\
    2 & Calling context tree and summary profile & 262,930 function nodes \\
    3 & Per-rank values for about 60 code regions & about 8M values \\
    4 & Select MPI ranks for initial tracing & 8 MPI ranks \\
    5 & Full main-thread traces for the 8 selected ranks & 3.7M records each \\
    6 & 0.2--5\,s window around each stall, one MPI rank per compute node & 4,096 timelines $\times$ 5 stalls \\
    7 & Every MPI rank in the origin region of the grid & 216 timelines \\
    \bottomrule
  \end{tabular}
\end{table}

The first two stages are inexpensive, and the agent used them to establish the shape of the execution before examining any parallel profiles or execution traces. Requesting metric descriptions returned all collected performance metrics, and requesting profile descriptions returned all parallel execution contexts: MPI ranks, CPU threads, and GPU streams. Requesting the calling context tree while pruning line statements and loops reduced the tree size from 845,114 calling contexts to 262,930 function nodes, preserving the information the analysis needed. The agent then extracted the summary profile for the pruned calling context tree. The third stage is where the cost of scale appears. To compare parallel profiles across all 32,768 MPI ranks, the agent extracted per-rank values of four performance metrics for about 60 critical code regions. It then used these values to choose which MPI ranks were worth tracing. It selected eight: a rank at the median, both ends of the MPI-time distribution, both ends of the GPU-wait distribution, the slowest and the fastest startups, and one randomly chosen rank.

The agent then extracted the entire main-thread execution traces for these eight MPI ranks, resolving each trace record through the entire unpruned calling context tree so that no frames were lost. Segmenting these execution traces into time steps revealed both the structure of the time-step loop and the machine-wide stalls that we describe later in this section. In the last two stages, the agent inverted the analysis pattern: having first read everything about a few MPI ranks, it then read a little about many MPI ranks. For each stall, it read a 0.2--5\,s window of the execution trace for one MPI rank on each of the 4,096 compute nodes. Finally, in the region of the process grid that blocked first, it read all MPI ranks rather than one per compute node, to determine which individual MPI rank blocked first. Staging is what makes agent-driven performance analysis practical at scale: rather than searching an entire 3.5\,TB performance database, the agent asks a sequence of narrow questions, each chosen based on what the previous answer showed.

\subsection{Where an Average Rank Spends Its Time}
\begin{figure}[t]
  \centering
  \includegraphics[width=\columnwidth]{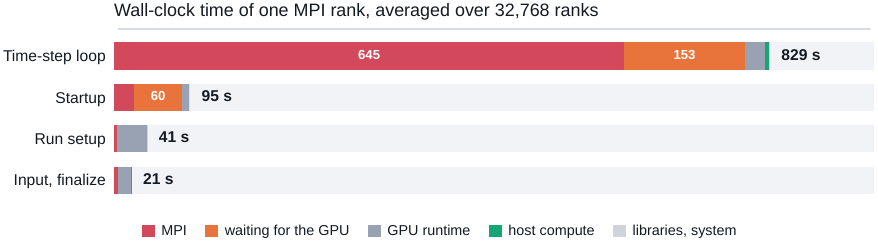}
  \caption{Wall-clock time of an average MPI rank in the LAMMPS execution, split by execution phase and by kind of activity. The time-step loop spends most of its time in MPI or waiting for the GPU.}
  \label{fig:lammps-breakdown}
\end{figure}

The agent classified the time in the summary profile into MPI, GPU synchronization, and GPU runtime, as shown in Figure~\ref{fig:lammps-breakdown}. MPI time accounts for 68.5\% of the wall-clock time of an average MPI rank, and waiting for the GPU accounts for 21.5\%. Host-side computation accounts for only 0.4\%, while nearly all of the actual work happens on the GPU, which is busy 13.8\% of the time. Each MPI rank therefore spends 90\% of its time waiting rather than computing.

The agent also discovered that, of the 41.4 seconds each MPI rank spends in run setup, 37.9 were charged to the GPU runtime but turned out not to be actual GPU work. The first time each Kokkos GPU kernel is launched, \texttt{hipFuncGetAttributes} makes the HIP runtime load the kernel's code object, which calls \texttt{pathconf}, then \texttt{statvfs}, then \texttt{statfs} on the library file. With 32,768 MPI ranks issuing these calls against a shared file system, \texttt{\_\_GI\_\_\_statfs} becomes a bottleneck and the major contributor to the cost of the run setup.

\subsection{Load Balance Across Thousands of Ranks}
The summary profile shows where time is spent; the parallel profiles show how it is distributed across parallel execution contexts. The agent analyzed the distribution of MPI time, time waiting for the GPU, and GPU work across all 32,768 MPI ranks. Table~\ref{tab:lammps-balance} lists the per-rank distribution of compute work and waiting.

\begin{table}[t]
  \caption{Per-rank distribution of compute work and waiting in the LAMMPS execution. GPU work is balanced to within 0.75\%, MPI time varies by 2.8\%, and time waiting for the GPU by 8.4\%; the sums of the anti-correlated pairs are nearly constant. CV is the coefficient of variation.}
  \label{tab:lammps-balance}
  \footnotesize
  \setlength{\tabcolsep}{3pt}
  \begin{tabular*}{\columnwidth}{@{\extracolsep{\fill}}lrrrrrr@{}}
    \toprule
    Per MPI rank & Min & Median & Mean & Max & CV & Max/ \\
                 & (s) & (s)    & (s)  & (s) & (\%) & mean \\
    \midrule
    Application total            & 984.7 & 992.4 & 991.4 & 993.9 &  0.21 & 1.003 \\
    LJ pair kernel (GPU)         &  87.6 &  91.6 &  91.5 &  93.6 &  0.75 & 1.022 \\
    MPI                          & 641.0 & 676.9 & 682.1 & 751.9 &  2.76 & 1.102 \\
    GPU wait                     & 155.8 & 220.0 & 214.2 & 247.5 &  8.35 & 1.156 \\
    MPI + GPU wait               & 868.1 & 897.0 & 896.3 & 914.2 &  0.56 & 1.020 \\
    Kokkos init.                 &  11.3 &  69.7 &  66.3 &  91.9 & 27.66 & 1.386 \\
    Comm.\ setup                 &   0.0 &  22.3 &  25.6 &  80.9 & 71.73 & 3.153 \\
    Kokkos init.\ + comm.\ setup &  79.6 &  91.9 &  91.9 &  92.2 &  0.11 & 1.003 \\
    \bottomrule
  \end{tabular*}
\end{table}

\begin{figure}[t]
  \centering
  \includegraphics[width=\columnwidth]{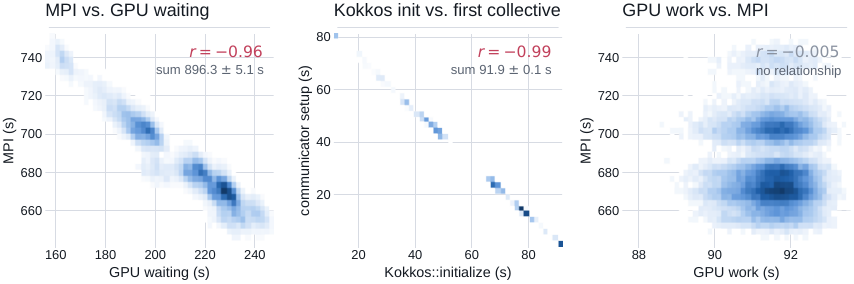}
  \caption{Two-dimensional histograms for the LAMMPS execution. MPI time and time waiting for the GPU are anti-correlated at $-0.96$ (left), \texttt{Kokkos::initialize} and the communicator setup that follows it are anti-correlated at $-0.99$ (middle), and GPU work and MPI time show no relationship (right).}
  \label{fig:lammps-correlations}
\end{figure}

The time spent in the Lennard-Jones (LJ) pair GPU kernel, which consumes the majority of GPU kernel execution time in the time-step loop, varies across MPI ranks by only 0.75\%. Therefore, no MPI rank is slow because it was given more GPU work. In contrast, MPI time varies by 2.8\%, time waiting for the GPU by 8.4\%, and time spent in \texttt{Kokkos::initialize} by 27.7\%. Figure~\ref{fig:lammps-correlations} shows the correlation between different compute and waiting times. MPI time and time waiting for the GPU are almost perfectly anti-correlated ($r = -0.96$), and their sum varies across MPI ranks by only 0.56\%: a rank that spends more time in MPI spends correspondingly less time waiting for the GPU. Meanwhile, the GPU work a rank performs shows almost no correlation with its MPI time ($r = -0.005$). These results indicate not a load imbalance in the work itself, but lockstep coupling between MPI ranks. The time-step loop advances in step, so each rank's time is set by its slowest partner rather than by anything the rank does itself; where a rank happens to arrive early, the waiting simply moves from one call to the other.

The same pattern explains the spread in the time spent in \texttt{Kokkos::initialize}. The communicator setup that follows is the first collective call of the execution, so it holds every MPI rank until the slowest arrives. Individually, the two vary across MPI ranks by 27.7\% and 71.7\%, but they are anti-correlated at $-0.99$, and their sum varies by only 0.11\%. Initialization therefore makes no MPI rank slower; it only decides which MPI ranks wait and which are waited for.

\subsection{Reconstructing the Time-Step Loop from Traces}
\begin{figure}[t]
  \centering
  \includegraphics[width=\columnwidth]{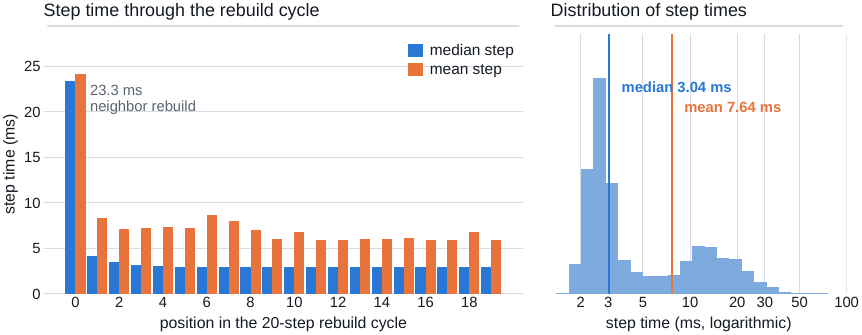}
  \caption{Left: step time by position in the 20-step neighbor-rebuild cycle. Right: the distribution of all 110,609 time steps on a logarithmic scale. Results are shown for the MPI rank with median MPI time; the other seven traced MPI ranks agree within 3\%.}
  \label{fig:lammps-steps}
\end{figure}

To understand the time-varying behavior of the execution, the agent segmented the main-thread execution traces of the eight representative MPI ranks into time steps. Each time step was counted from an entry into \texttt{initial\_integrate}, which LAMMPS executes exactly once per step. Segmentation produced 110,609 time steps over an 845.3-second loop, with neighbor lists rebuilt every 20 steps, as shown in Figure~\ref{fig:lammps-steps}. The median step takes 3.04\,ms, the mean step takes 7.64\,ms, and the 99th-percentile step takes 32.5\,ms. Position 0 of the rebuild cycle is the rebuild itself, whose median of 23.3\,ms and mean of 24.1\,ms are close together. At each of the other nineteen positions, the median sits near 2.9\,ms while the mean sits between 5.9 and 8.6\,ms, two to three times higher. The gap between the median and the mean is therefore not caused by the rebuild; it is present at every other position of the cycle.

The distribution of all time steps is bimodal: a sharp peak at the typical 3\,ms and a second, broader population an order of magnitude slower. Table~\ref{tab:lammps-slow} shows what that second population costs. Time steps longer than twice the median account for 75.1\% of the time-step loop, time steps longer than five times the median for 46.7\%, and time steps longer than ten times the median for 15.0\%. Had every time step run at the median for its position in the rebuild cycle, the time-step loop would have finished in 446.7 seconds instead of 845.3: nearly half of the loop time is the excess of slow steps over their typical length.

The agent then compared the compute and waiting time of a typical step, within 1.2 times the median, with those of a step more than ten times slower than the median. The typical step lasts 2.6\,ms and spends 88\% of its time waiting for the GPU and only 0.15\,ms in MPI. The slow step lasts 232.9\,ms and spends 94\% of its time in MPI. The GPU work takes less than 5\,ms in both steps, so the slow step is not slow because it computes more; it spends two hundred milliseconds waiting for a message.

\begin{table}[t]
  \caption{What slow time steps cost the LAMMPS time-step loop. Time steps longer than twice the median account for 75.1\% of the loop time.}
  \label{tab:lammps-slow}
  \small
  \begin{tabular*}{\columnwidth}{@{\extracolsep{\fill}}lrrrr@{}}
    \toprule
    Time steps longer than & Steps & Share & Loop time & Share \\
    \midrule
    2$\times$ median (6.1\,ms)     & 36,818  & 33.3\%  & 635.0\,s & 75.1\% \\
    5$\times$ median (15.2\,ms)    & 14,740  & 13.3\%  & 395.1\,s & 46.7\% \\
    10$\times$ median (30.4\,ms)   & 1,542   & 1.4\%   & 126.9\,s & 15.0\% \\
    100$\times$ median (304\,ms)   & 36      & 0.03\%  & 67.0\,s  & 7.9\% \\
    All time steps                 & 110,609 & 100\%   & 845.3\,s & 100\% \\
    \bottomrule
  \end{tabular*}
\end{table}

\subsection{Diagnosing a Machine-Wide Stall}
Table~\ref{tab:lammps-slow} shows that a few time steps ran more than a hundred times longer than the median. Extracting every wait longer than 0.3 seconds from the execution traces revealed 37 stalls on one traced MPI rank, and the same 37 stalls appeared on all eight traced MPI ranks. The agent discovered that these stalls are scattered irregularly through the execution, but their lengths are not irregular: 29 of the 37 last between 1.79 and 1.94 seconds, with a median of 1.878 seconds. A delay produced by the application, such as an MPI rank with more atoms to integrate or a slow file system access, would not produce nearly the same duration 29 times. A repeated pattern of uniform length is consistent with a fixed timeout in the communication stack, although confirming it would require system-level information that our performance measurements do not capture. The longest stall lasted 4.1 seconds, close to twice the length of the uniform ones.

\begin{figure}[t]
  \centering
  \includegraphics[width=\columnwidth]{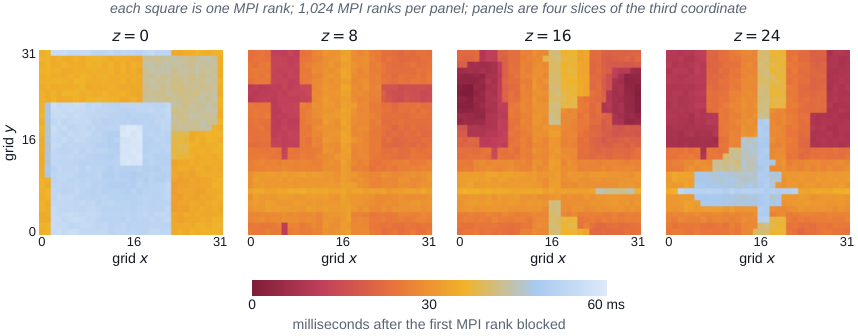}
  \caption{How the 4.1-second stall spread through the machine in the LAMMPS execution. One MPI rank per compute node is placed on LAMMPS's $32 \times 32 \times 32$ process grid. Four slices of the third coordinate ($z = 0, 8, 16, 24$) are shown, colored by when each MPI rank blocked relative to the first.}
  \label{fig:lammps-wave}
\end{figure}

To determine what happens during a stall, the agent used a window scan. For the 4.1-second stall, it scanned a five-second window of the execution trace for one MPI rank on each of the 4,096 compute nodes and placed each MPI rank on LAMMPS's $32 \times 32 \times 32$ process grid, colored by the moment it blocked, as shown in Figure~\ref{fig:lammps-wave}. The stall is a wave. It begins in a small region of the process grid, around cells (0--2, 21--25, 16--18), and reaches the far side of the machine within 60\,ms. Every MPI rank then waits the same $4.135 \pm 0.007$ seconds, and entry and exit times correlate at 0.87, so MPI ranks are released in roughly the order in which they blocked.

The agent ruled out the obvious explanations. The cause is not ordinary drift between MPI ranks: just before the stall, the MPI ranks were within 19.2\,ms of one another, and then they blocked over a 60\,ms window, on average 40.1\,ms after starting their last step, in an order unrelated to their earlier positions. Nor is the cause one slow MPI rank: all selected MPI ranks spent the entire stall inside MPI, and the longest any of them spent outside MPI was 48\,ms, just after the stall ended. Nor is it a single stuck message: the first 16 MPI ranks to block sat on 12 different compute nodes and blocked within 1.6\,ms of one another, whereas one delayed message would appear first at its two endpoints, not on a dozen compute nodes at once. This suggests that the delay originates in message delivery rather than in any rank's own work.

To determine whether this pattern repeats, the agent scanned four more stalls the same way. Table~\ref{tab:lammps-stalls} shows the results for all five. The three regional waves each begin in a different region of the process grid, which makes a single faulty compute node or network link an unlikely cause. The remaining two stalls differ in kind. One reaches every MPI rank within 2.4\,ms, less than a single time step, which, with point-to-point messages, suggests a pause affecting the entire network. The other spreads slowly, over 1.5 seconds from a single point, and holds MPI ranks for noticeably different lengths of time ($1.036 \pm 0.255$ seconds), which is closer to what one late MPI rank would produce.

\begin{table}[t]
  \caption{The five stalls examined with the machine-wide window scan in the LAMMPS execution. Spread is the interval between the first and the last MPI rank to block.}
  \label{tab:lammps-stalls}
  \footnotesize
  \setlength{\tabcolsep}{3pt}
  \begin{tabular*}{\columnwidth}{@{\extracolsep{\fill}}rrrll@{}}
    \toprule
    Stall at & Length & Spread & Origin on the & Character \\
    (s)      & (s)    & (ms)   & process grid  &           \\
    \midrule
    403.4 & $1.036 \pm 0.255$ & 1,499.6 & (14--17, 7--11, 16)    & slow wave \\
    440.5 & $4.135 \pm 0.007$ &    59.7 & (0--2, 21--25, 16--18) & regional wave \\
    476.3 & $0.390 \pm 0.007$ &     2.4 & none                   & global pause \\
    553.8 & $1.899 \pm 0.007$ &    54.9 & (18--20, 0--4, 24)     & regional wave \\
    895.5 & $1.894 \pm 0.008$ &    58.3 & (10--12, 1--4, 0--8)   & regional wave \\
    \bottomrule
  \end{tabular*}
\end{table}

\section{Evaluating the Interface and the Guidance}\label{sec:evaluation}
The case studies showed that an agent paired with the \hpcanalysis{} framework and guided by our analysis methodology can drive the analysis of parallel applications in depth and detect critical performance features. However, they did not evaluate how much the interface and the guidance themselves contribute to the analysis. An agent does not need \hpcanalysis{} to read a performance database: every HPCToolkit database ships with a specification of its format, and an agent can write its own readers from it. We therefore compared three configurations of the same agent:

\begin{itemize}
  \item \textbf{No interface and no guidance.} The agent was given only the performance database. It read the format specification shipped inside it and wrote its own readers.
  \item \textbf{Interface without guidance.} The agent was given the performance database and the \hpcanalysis{} framework, but no guidance about the analysis methodology described in Section~\ref{sec:methodology}.
  \item \textbf{Interface with guidance.} The agent was given the performance database, the \hpcanalysis{} framework, and the guidance about the analysis methodology described in Section~\ref{sec:methodology}; this is the configuration we used for the case studies.
\end{itemize}

With each configuration, we analyzed the QMCPACK execution on Aurora and the LAMMPS execution on Frontier, performing four analysis runs per configuration on each execution. Each analysis run was a fresh session of the same Claude Opus~5 model, in its own working directory and with no memory of the other sessions. Each analysis run received a single prompt asking the agent to examine the performance database and report key findings. Every configuration recovered the parallel topology, the total CPU time, the wall-clock time reconstructed from the execution traces, the share of time in each execution phase, and the dominant code regions. For LAMMPS, all three configurations concluded that the execution is communication bound, that the GPUs are idle for most of the time-step loop, and that the waiting reflects coupling between MPI ranks rather than load imbalance.

For QMCPACK, only the two configurations that used the \hpcanalysis{} framework identified the anonymous GPU kernels, by reconstructing their names from the CPU calling contexts that launched them. These two configurations also discovered that the same spline upload took around 0.37 seconds on even-numbered MPI ranks and around 0.66 seconds on odd-numbered MPI ranks, with identical GPU kernel execution time. The configuration that also had the guidance tested the distinction between load imbalance and coupling explicitly, reporting work variation below 3\% across MPI ranks, CPU threads, and GPU streams. For LAMMPS, it was the only configuration that scanned a window around machine-wide stalls across compute nodes and distinguished several kinds of stalls within the execution: waves, slow waves, and the global pause.

The configuration that worked on raw performance data made the same error on both databases. Every calling context in a database carries a numeric identifier; the identifiers are unique but not consecutive. In the QMCPACK database, 48,870 calling contexts are numbered over a range that ends at 80,737, so 31,867 values are never used. The configuration took the largest identifier it encountered as the number of calling contexts, compared it with the number actually stored, and reported the difference as missing data. It made the same error on the LAMMPS database. These results show that an agent that writes its own readers can compute the right numbers but cannot always know what they mean. Their meaning depends on how the performance measurements were made, not on the bytes on disk, and it is what the interface and the guidance encode.

\subsection{Applications the Guidance Has Not Seen}
To test whether the benefit carries over to other executions, we analyzed seven performance databases of six additional applications: a GEM~\cite{gem} execution across 8 MPI ranks on one compute node with GPU offload on Frontier; a GAMESS~\cite{gamess} execution across 40 MPI ranks on five compute nodes with load imbalance on Frontier; and CNS-libParanumal~\cite{libparanumal}, AMR-Wind~\cite{amrwind}, CosmicTagger~\cite{cosmictagger}, and OpenMC~\cite{openmc} executions, each on one compute node with four NVIDIA A100 GPUs on Polaris. For CNS-libParanumal, we collected two performance databases; the second one was measured with GPU instruction sampling instead of GPU activity timing. We compared two configurations: the agent alone, which wrote its own readers and worked on raw performance data, and the agent with the interface and the guidance. We ran four repetitions of each configuration on each performance database, each in a fresh session of the same model with no memory of the others, and with the same prompt asking about the overall performance of the execution.

Before running any configuration, we examined each performance database and prepared a checklist of its performance features, including the collected performance metrics, the parallel topology, the critical code regions, the major bottlenecks, the distribution across MPI ranks, CPU threads, and GPU streams, load imbalances, time-varying behavior within and across execution traces, the root of the calling context tree that holds the main function and the execution time under that root, and the performance profiles that collected no samples. Across the seven performance databases, the checklists contain 75 items. For each performance database, we also prepared three error items, 21 in total, that describe common analysis mistakes, such as reporting per-thread real time as time spent computing, although real-time sampling also captures waiting, or reporting the exclusive cost of GPU kernel execution as stored in the performance database instead of deriving it. A configuration is credited with an item when most of its four runs report it.

Table~\ref{tab:eval-new} shows the results. The agent alone recovered 55 of the 75 items, while the agent with the interface and the guidance recovered 66. The agent alone also made four wrong assertions, while the agent with the interface and the guidance made two. Five of the items that only the configuration with the interface and the guidance recovered concern the shape of the calling context tree. For performance databases with more than one root, this configuration correctly stated what each root holds, while the agent alone did not do so for any such database. The difference was most pronounced for the GAMESS execution, whose performance database has three roots, including a thread pool waiting at barriers and the application's own work: the agent alone reported a single CPU time summed across all roots and did not recover the execution time under the main function.

\begin{table}[t]
  \caption{What each agent configuration established about seven performance databases of six additional applications. Recovered: checklist items reported; Wrong: wrong assertions made. A: agent alone; B: agent with the interface and the guidance.}
  \label{tab:eval-new}
  \footnotesize
  \setlength{\tabcolsep}{4pt}
  \begin{tabular*}{\columnwidth}{@{\extracolsep{\fill}}lrrrrr@{}}
    \toprule
    & \multicolumn{3}{c}{Recovered} & \multicolumn{2}{c}{Wrong} \\
    \cmidrule(lr){2-4} \cmidrule(l){5-6}
    Performance database & Items & A & B & A & B \\
    \midrule
    GEM, 8 MPI ranks on 1 compute node           &  9 &  7 &  9 & 0 & 0 \\
    GAMESS, 40 MPI ranks on 5 compute nodes      & 11 &  9 & 11 & 0 & 0 \\
    CNS-libParanumal                             & 11 &  7 &  9 & 1 & 0 \\
    CNS-libParanumal, GPU instruction sampling   & 12 &  8 &  9 & 1 & 1 \\
    AMR-Wind                                     & 11 &  9 & 11 & 0 & 0 \\
    CosmicTagger                                 & 12 &  8 &  9 & 1 & 1 \\
    OpenMC                                       &  9 &  7 &  8 & 1 & 0 \\
    \midrule
    All seven performance databases              & 75 & 55 & 66 & 4 & 2 \\
    \bottomrule
  \end{tabular*}
\end{table}

The second difference is consistency. The agent alone could detect critical performance features such as critical code regions, major bottlenecks, load imbalances, and empty performance profiles, but not always in the majority of its analysis runs, which is what earns credit. The configuration with the interface and the guidance detected these features in every analysis run. Given a single prompt about the overall performance, an agent that uses the \hpcanalysis{} framework and follows our analysis methodology therefore detects performance features more consistently and accurately. This configuration recovered 66 items from that single prompt alone; the remaining items could likely be recovered by directing the agent at specific performance features.

\section{Conclusion}\label{sec:conclusion}
In this paper, we presented an agentic workflow for analyzing the performance of heterogeneous and large-scale parallel applications with the \hpcanalysis{} framework. We defined an application-agnostic analysis methodology that proceeds from the structure of the measurement to the performance profiles and execution traces, and we instructed the agent how to apply it when analyzing applications with \hpcanalysis{}, reading only the slices of data that each analysis step requires.

Using this agentic workflow, we analyzed two executions in depth. For a hybrid CPU--GPU execution of QMCPACK on Aurora, the agent examined major bottlenecks, execution phases, GPU utilization, data movement, and load balance across MPI ranks, CPU threads, and GPU streams, and reconstructed the execution's time-varying behavior from execution traces. Among other findings, it discovered that the GPUs were busy only 10.7\% of the time and that the OpenMP worker threads spent most of their time waiting for the main thread of each MPI rank, which did the actual work. For an execution of LAMMPS on Frontier across 32,768 MPI ranks, which produced 3.5\,TB of performance data, the agent read the database in stages and discovered that the waiting across MPI ranks reflects coupling rather than load imbalance, with MPI time and time waiting for the GPU anti-correlated at $-0.96$; that nearly half of the time-step loop time is the excess of slow steps over their typical length; and that machine-wide stalls can begin in a small region of the process grid and spread across the whole machine within 60\,ms.

Finally, we compared an agent that works on raw performance data with an agent that uses the \hpcanalysis{} framework and our analysis methodology. On seven performance databases of six additional parallel applications, the agent with the interface and the guidance recovered 66 of 75 checklist items, against 55 for the agent alone, and made two wrong assertions instead of four. These results show that an interface that encodes how performance data was measured, together with a detailed methodology for analyzing it, makes agent-driven performance analysis more accurate and more consistent, and practical at the scale of today's largest supercomputers.

\section*{Use of Generative AI}
All figures in the case studies were generated by Claude Code, as stated in the paper. The text was written by the authors, who also used Claude Code for light editing and polishing, such as correcting grammar and reorganizing text.

\begin{acks}
John Mellor-Crummey collected performance measurements for the QMCPACK execution on Aurora and provided feedback on this work. Jonathon Anderson collected performance measurements for the large-scale LAMMPS execution on Frontier.

This work was supported in part by UT-Battelle, LLC subcontract CW54422 (DOE Prime DE-AC05-00OR22725), LLNL subcontracts B665301 and B670681 (DOE Prime DE-AC52-07NA27344), ANL subcontract 4F-60094 (DOE Prime DE-AC02-06CH11357), and a contract from TotalEnergies E\&P Research \& Technology USA, LLC.

This work used resources of the Oak Ridge Leadership Computing Facility, a DOE Office of Science User Facility at Oak Ridge National Laboratory, supported under contract DE-AC05-00OR22725. It also used resources of the Argonne Leadership Computing Facility, a DOE Office of Science User Facility at Argonne National Laboratory, based on research supported by the U.S.\ DOE Office of Science--Advanced Scientific Computing Research Program under contract DE-AC02-06CH11357.
\end{acks}

\balance

\bibliographystyle{ACM-Reference-Format}
\bibliography{references}

\end{document}